\documentclass[10pt,a4paper]{article}
\usepackage[margin=22mm,top=20mm,bottom=22mm]{geometry}
\usepackage{amsmath,booktabs,tabularx,array,graphicx}
\usepackage[hidelinks]{hyperref}
\usepackage{caption}
\renewcommand{\arraystretch}{1.17}
\hypersetup{unicode=true,pdftitle={Familiarity-Aware Score Adjustment for Recommendation: An Empirical Study Across Five Tasks},pdfkeywords={sequential recommendation, repeat consumption, exploration, creator familiarity, ID embeddings, candidate grouping, score adjustment, KuaiRec, TA-Rec}}
\newcommand{\manuscriptauthors}{Liang Chen}
\hypersetup{pdfauthor={\manuscriptauthors}}
\title{Familiarity-Aware Score Adjustment for Recommendation: An Empirical Study Across Five Tasks}
\author{\manuscriptauthors}
\begin{document}
\begin{center}
{\LARGE\bfseries Familiarity-Aware Score Adjustment for Recommendation\par}
\vspace{2mm}
{\large An Empirical Study Across Five Tasks\par}
\vspace{2mm}{\normalsize\manuscriptauthors\quad (Tsinghua University)\par}
\end{center}
\begin{abstract}
Sequential recommenders already learn from interaction histories. We study how much their rankings improve when candidates familiar to a user and candidates new to that user receive an explicit score adjustment, and when each group benefits from its own scorer. We compare the same baseline architecture with and without one validation-selected adjustment on KuaiLive, Twitch, Yambda, VTuber, and KuaiRec. Each KuaiRec scoring rule also selects its training epoch. Across the five tasks, mean relative gains in test normalized discounted cumulative gain (NDCG) range from 0.9\% to 30.7\%, with gains at all three seeds on every task. The value of separate scorers depends on the task and the model. On KuaiLive, a shared encoder with a history-aware output layer achieves nearly the same NDCG@20 as two separate scorers with about one quarter of their trainable parameters. On Twitch a different scorer for new streamers improves their ranks, while splitting LiveRec into two models lowers overall NDCG. These comparisons identify a low-cost baseline and show where modeling one group separately pays off.
\end{abstract}
\section{Introduction}

A listener's history can tell a recommender which songs the listener tends to like and which songs they have heard before. A model can rank familiar songs well against one another and still place them too low relative to new songs. An explicit familiarity adjustment changes this second decision while preserving the order within each group. Here \emph{new} means absent from the history available for that user at the request time. On KuaiRec, familiarity refers to the creator of a previously unseen video.

The Boost rule raises the scores of previously seen items \cite{latifi2021session}. RepRec and ExpRec take a different approach and train separate scorers for familiar and new stores \cite{li2024right}. We examine these two decisions in turn. First, we measure the gain from explicitly adjusting the relative scores of familiar and new candidates on top of models that already use history. The KuaiLive baseline even includes a learned bias for previously seen streamers. Second, we test when the adjusted model is sufficient and when changing the scorer for one or both groups yields a further gain. Single-group replacements, shared-encoder controls and parameter counts let us relate that gain to the part of the model that changes.

\section{Tasks and evaluation}

The models use identifiers (IDs) and interaction histories. On KuaiLive and Twitch we rank streamers who are live at the time of the request, and on VTuber we rank active chat channels. These candidate sets reflect the choices available at that moment. A familiar candidate is a streamer the viewer previously clicked on KuaiLive, a streamer in the released 16-event Twitch history, a channel where the viewer previously chatted on VTuber, or a song the listener previously played on Yambda. On KuaiRec we rank only first-exposure videos from the deduplicated log, so familiarity captures prior viewing of the same creator's other work (Appendix~\ref{reconstruction}).

The adjustment changes where familiar and new candidates appear relative to one another. We therefore evaluate both groups in one ranked list and retain the target's position in that list for group-level analyses. The three live tasks use mean NDCG@20 per request to measure how high the next streamer or channel appears in the top 20. On KuaiRec we first average NDCG@20 within each viewer, giving each viewer equal weight regardless of their number of requests. On Yambda-50M Listen+ we use the official NDCG@10 to compare directly with the published music baselines \cite{ploshkin2025yambda}. Table~\ref{five} measures gains against each task's baseline on the same requests and candidates (Appendix~\ref{protocols}).

\section{Scoring familiar and new candidates}

Prior studies of sequential and next-basket recommendation evaluate repeat and new targets separately to explain overall performance \cite{li2023repetition,li2023basket}. Our comparisons include RepeatNet, which learns when to recommend a previously consumed item \cite{ren2019repeatnet}, and Softmax-CPR, which uses history in the output layer \cite{chang2024copy}.

\textbf{Adjusting a single model.} For request $x$, let $F(x)$ and $N(x)$ denote the familiar and new eligible candidates. On four tasks we add one validation-selected offset $b$ to the model's original score $s_i$ for each familiar candidate.
\[
   s'_i=s_i+b\,\mathbf{1}\{i\in F(x)\}.
\]
The order within each group stays fixed. The fraction of probability assigned to familiar candidates can still vary with the request. On VTuber we instead normalize scores inside each group and give the familiar group a validation-selected fraction $q_F$ of the total probability.
\[
 p(i\mid x)=q_g\,\frac{\exp s_{g,i}}{\sum_{j\in g(x)}\exp s_{g,j}},
 \qquad i\in g(x),\quad g\in\{F,N\},\quad q_N=1-q_F .
\]
With one model, $s_{g,i}=s_i$. With two scorers, each supplies its own scores for its group. A fixed $q_F$ assigns the same total probability to the familiar group on every request where both groups are present. If one group is empty, the other receives all the mass.

\textbf{Learning separate scorers.} A group-specific expert learns from requests whose target belongs to that group, with the target competing against eligible candidates from the same group. At inference time both groups compete in the merged list above. On KuaiLive we replace the shared SASRec \cite{kang2018sasrec} scorer on the familiar side, the new side, or both. We also compare a shared Softmax-CPR encoder \cite{cprcode} with separately parameterized encoders using the same batch schedule and checkpoint-selection rule. On Twitch we hold the familiar-streamer NARM \cite{li2017narm} fixed and compare NARM with HGN \cite{ma2019hgn} for new streamers.

\textbf{Selection and evaluation.} Each model uses seeds 42, 43 and 44 for the main comparison and is evaluated on the same requests and candidates as its baseline. On KuaiRec each scoring rule selects its own training epoch on validation data, so its gain includes checkpoint selection. Yambda carries the selected offset into the official training-set refit (Appendix~\ref{protocols}).

\section{Results}

\subsection{A single adjustment improves NDCG on all five tasks}

Panel A of Table~\ref{five} keeps the baseline architecture fixed. The adjusted scoring procedure improves overall test NDCG at each of the three seeds on all five tasks (Appendix~\ref{seeds}). The KuaiRec gain includes validation-based epoch selection. We compiled panel B after testing. For each task, we report the ID-based configuration with the highest mean test NDCG across seeds 42, 43 and 44 among those compared under that task's main protocol. Validation data guided decisions within each configuration, such as the score adjustment or training epoch. Panel B measures the total gain over the original baseline, including changes to width, training or the scorers.

\begin{table}[!htbp]
\centering\small\renewcommand{\arraystretch}{1.04}
\setlength{\tabcolsep}{4pt}
\caption{Test NDCG on five tasks. Gains in both panels use the original score in A. For KuaiRec, each scoring rule selects its checkpoint on validation data. Yambda uses NDCG@10 and the other tasks use NDCG@20. KuaiLive ranks all live streamers. Differences and percentages use unrounded three-seed means.}\label{five}
{\small\bfseries A. Gain from adjusting familiar and new candidates with the baseline model\par}\vspace{1pt}
\begin{tabularx}{\linewidth}{@{}l >{\raggedright\arraybackslash}X r r r r@{}}
\toprule
\textbf{Dataset} & \textbf{Model we trained} & \textbf{Original} & \textbf{Adjusted} & \textbf{Difference} & \textbf{Relative gain} \\
\midrule
KuaiLive & SASRec & 0.32966 & 0.34802 & +0.01836 & +5.6\% \\
Twitch & LiveRec & 0.57705 & 0.58204 & +0.00500 & +0.9\% \\
Yambda & SASRec (64) & 0.07291 & 0.09530 & +0.02238 & +30.7\% \\
VTuber & SASRec (64) & 0.83500 & 0.84676 & +0.01176 & +1.4\% \\
KuaiRec & GRU & 0.03020 & 0.03187 & +0.00167 & +5.5\% \\
\bottomrule
\end{tabularx}
\par\smallskip
{\small\bfseries B. Highest three-seed mean test NDCG among the ID-based configurations compared\par}\vspace{1pt}
\begin{tabularx}{\linewidth}{@{}l >{\raggedright\arraybackslash}X r r r r@{}}
\toprule
\textbf{Dataset} & \textbf{Our configuration} & \textbf{Original (A)} & \textbf{Final} & \textbf{Difference} & \textbf{Relative gain} \\
\midrule
KuaiLive & Separate SASRec models for familiar and new streamers & 0.32966 & 0.36901 & +0.03935 & +11.9\% \\
Twitch & NARM for familiar streamers, HGN for new streamers & 0.57705 & 0.61202 & +0.03497 & +6.1\% \\
Yambda & 128-dimensional SASRec with a familiar-song offset & 0.07291 & 0.10579 & +0.03288 & +45.1\% \\
VTuber & Average two 64-dimensional SASRec models, then adjust & 0.83500 & 0.84926 & +0.01426 & +1.7\% \\
KuaiRec & TA-Rec with ranking loss and familiarity-adjusted selection & 0.03020 & 0.03548 & +0.00528 & +17.5\% \\
\bottomrule
\end{tabularx}
\end{table}

On Yambda, adjusting scores at width 64 takes SASRec from 0.07291 to 0.09530 NDCG@10 (+30.7\%). Widening the model alone takes it to 0.08598. Combining both changes yields 0.10579, a total gain of 45.1\% over the original model and a further 11.0\% over the adjusted 64-dimensional model. On VTuber the adjusted single model (0.84676) already outperforms separate models for familiar and new channels (0.84518). Averaging two shared models adds a further 0.00250, to 0.84926, after adjustment (Appendix~\ref{controls}).

\subsection{Replacing the familiar-streamer scorer on KuaiLive and the new-streamer scorer on Twitch}

On KuaiLive the shared SASRec with an additive offset scores 0.34802 on all live streamers. The configurations with an expert on the familiar side, the new side, and both sides score 0.36754, 0.35079, and 0.36901. All three also switch to within-group normalization with a validation-selected group weight. Relative to 0.34802, the familiar-side configuration thus achieves 93\% of the improvement of the two-expert configuration. This ratio includes the change in how the groups are merged. A separate comparison holds each request's original group probabilities fixed. Relative to the original 0.32966, the familiar-side replacement reaches 0.35424 and the new-side replacement 0.32821 (Table~\ref{kuailive}).

The 0.36901 run trained each expert on its own group's batches and selected its epoch by within-group validation NDCG. In the Softmax-CPR comparison, both systems instead trained on batches mixing familiar and new targets and selected one checkpoint by overall validation NDCG after merging. Under that protocol, the separately parameterized encoders score 0.36768 with 115.98 million parameters. Shared Softmax-CPR scores 0.36759 with 29.04 million. The NDCG@20 gap is 0.00009.

On Twitch, with the familiar-streamer NARM held fixed, replacing NARM with HGN for new streamers and tuning the group weight on validation raises overall NDCG@20 from 0.60249 to 0.61202. New targets move up (0.27760 to 0.29886), while familiar targets score 0.86920 and 0.86909. Splitting the same LiveRec architecture gives the opposite result. Two group-specific models score 0.54457 versus 0.58204 for a single adjusted LiveRec (Appendix~\ref{twitchEnc}).

\subsection{Overall and group-level gains can diverge on KuaiRec}

We next examine whether the gain in overall NDCG is shared by videos from familiar and new-to-user creators. For this separate comparison, both models use the same fixed optimization settings, which differ from those of the TA-Rec configuration scoring 0.03548 in Table~\ref{five} \cite{mao2025ta}. They share the architecture and use the same deterministic two-step inference. The direct-ranking model uses the target video as a label and selects its checkpoint and offset with zero validation noise. Its counterpart also receives a corrupted target embedding during training and uses noisy validation for selection. Appendix~\ref{krTraining} gives the losses and learning rates.

Overall NDCG@20 rises from 0.02256 to 0.03330 under this joint change in training input and validation noise. The paired difference is +0.01074 (95\% interval $[0.00960,0.01192]$). NDCG@20 rises by 0.01703 for videos by new-to-user creators and falls by 0.01412 for videos by familiar creators, with the same directions at all three seeds (Figure~\ref{effects}). Each group score averages over viewers with a target in that group.

\smallskip\noindent\begin{minipage}{\linewidth}\centering
\includegraphics[width=0.94\linewidth]{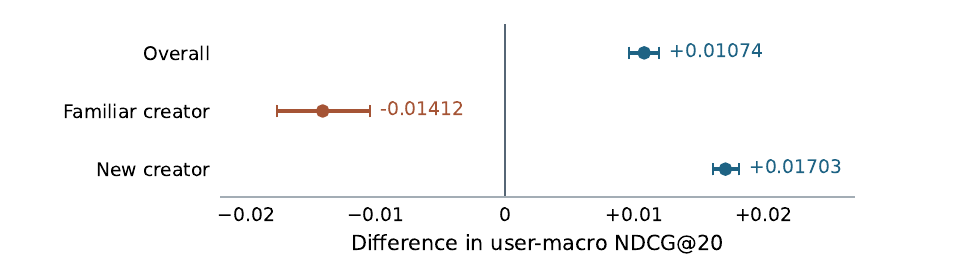}
\captionof{figure}{KuaiRec user-averaged NDCG@20 differences. Corrupted-target training with noisy validation is compared with history-only direct ranking with zero-noise validation. Both use deterministic inference. Dots are three-seed means. Lines show 95\% intervals from 2,000 paired user-bootstrap draws conditional on these seeds. The familiar and new creator groups include 4,216 and 6,368 users, respectively, and can overlap.}\label{effects}
\end{minipage}\par

\section{Published results and baselines on our test sets}

Table~\ref{published} separates published scores (A) from our runs on matched requests and candidate IDs (B). The clearest external comparison is Yambda-50M Listen+: adjusted SASRec at width 128 exceeds the best result in the dataset paper, ItemKNN, by 35.5\% under the official protocol.

\smallskip\noindent\begin{minipage}{\linewidth}
\centering\small
\setlength{\tabcolsep}{4pt}
\captionof{table}{Published benchmarks and baselines we trained. Each difference equals our NDCG minus the named reference in that row. Percentages use that reference as the denominator.}\label{published}
{\small\bfseries A. Scores reported by the dataset authors\par}\vspace{1pt}
\begin{tabularx}{\linewidth}{@{}l >{\raggedright\arraybackslash}X >{\raggedright\arraybackslash}X r r@{}}
\toprule
\textbf{Task} & \textbf{Published baseline} & \textbf{Our configuration} & \textbf{Difference} & \textbf{Relative gain} \\
\midrule
Yambda @10 & ItemKNN \cite[Table~6]{ploshkin2025yambda} 0.0781 & 128-d SASRec, adjusted 0.10579 & +0.02769 & +35.5\% \\
Twitch @10 & LiveRec + rep + av \cite[Table~2]{rappaz2021live} 0.5893 & NARM / HGN 0.59918 & +0.00988 & +1.7\% \\
KuaiLive @20 & LC-Rec \cite[Table~3]{qu2025kuailive} 0.4034 & Separate SASRec models 0.51049 & --- & --- \\
\bottomrule
\end{tabularx}
{\small\raggedright Yambda uses the official protocol. Twitch uses the published test candidates with a different validation metric for checkpoint selection. On KuaiLive the two studies drew candidates independently, and ours requires user history. The two KuaiLive scores are descriptive.\par}
\par\smallskip
{\small\bfseries B. Published methods we ran on the same requests and candidate IDs as our models\par}\vspace{1pt}
\begin{tabularx}{\linewidth}{@{}l >{\raggedright\arraybackslash}X >{\raggedright\arraybackslash}X r r@{}}
\toprule
\textbf{Task} & \textbf{Baseline we ran} & \textbf{Our configuration} & \textbf{Difference} & \textbf{Relative gain} \\
\midrule
Twitch @20 & Softmax-CP 0.59310 & NARM / HGN 0.61202 & +0.01891 & +3.2\% \\
KuaiLive @20 & Single SASRec 0.46901 & Separate SASRec models 0.51049 & +0.04147 & +8.8\% \\
KuaiLive @20 & RepeatNet 0.48302 & Separate SASRec models 0.51157 & +0.02855 & +5.9\% \\
\bottomrule
\end{tabularx}
{\small\raggedright Twitch and the KuaiLive SASRec comparison average three seeds. The KuaiLive RepeatNet comparison pairs seed 42 on 23,598 requests. RepeatNet training was stopped manually and validation selected epoch 7.\par}
\end{minipage}\par

On Twitch the released test candidates match, while checkpoint selection uses validation Hit@1 in the original paper and NDCG@20 here. Against our Softmax-CP run at rank 20, NARM/HGN gains mainly on new streamers (Table~\ref{twitch}). GDA-REIM also studies repeat consumption on Twitch-100k \cite{su2026gda}. Comparing its scores would require the item-to-streamer mapping and the availability lists for its test requests.

KuaiLive illustrates why candidate identity matters. Table~\ref{five} ranks all live streamers. Table~\ref{published} ranks the target against up to 10,000 sampled live alternatives, fixed across our runs but drawn independently of the original paper. Against RepeatNet on these matched candidates at seed 42, the separate models improve familiar-target NDCG@20 (0.84055 versus 0.77129) and lower new-target NDCG@20 (0.18415 versus 0.19610). The overall gain thus has a different source from the Twitch gain.

VTuber's release describes chat logs \cite{sigvt2022vtuber}, and the KuaiRec dataset paper evaluates conversational recommendation \cite{gao2022kuairec}. We compare models within our next-channel and first-exposure tasks. On KuaiRec, applying the familiar-creator adjustment and using it for checkpoint selection raises TA-Rec from 0.03271 to 0.03548 under the same training recipe. Against our strongest existing baseline, Mamba4Rec, the mean advantage is 0.00015. Mamba4Rec leads at seeds 42 and 44 (Table~\ref{kuaibaselines}).

\noindent\begin{minipage}{\linewidth}
\centering\small\renewcommand{\arraystretch}{1.08}
\setlength{\tabcolsep}{4pt}
\captionof{table}{KuaiRec on the same first-exposure test set (6,429 users, 89,616 requests). All runs are ours. The metric is user-macro NDCG@20. Panel B compares three-seed means.}\label{kuaibaselines}
{\small\bfseries A. Existing methods and our adaptations\par}\vspace{1pt}
\begin{tabularx}{\linewidth}{@{}>{\raggedright\arraybackslash}X r r r r@{}}
\toprule
\textbf{Model and scoring rule} & \textbf{Seed 42} & \textbf{Seed 43} & \textbf{Seed 44} & \textbf{Mean} \\
\midrule
\multicolumn{5}{@{}l}{\textbf{Existing methods we ran}} \\
GRU & 0.03307 & 0.03058 & 0.02694 & 0.03020 \\
DreamRec \cite{yang2023dream} & 0.00557 & 0.00494 & 0.00549 & 0.00534 \\
Mamba4Rec \cite{liu2024mamba} & 0.03484 & 0.03613 & 0.03502 & 0.03533 \\
\midrule
\multicolumn{5}{@{}l}{\textbf{Our adaptations and training control}} \\
GRU with familiar-creator adjustment & 0.03462 & 0.03237 & 0.02863 & 0.03187 \\
TA-Rec + ranking loss, unadjusted selection & 0.03250 & 0.03709 & 0.02855 & 0.03271 \\
Same TA-Rec, adjusted selection and scores & 0.03434 & 0.03903 & 0.03307 & 0.03548 \\
\bottomrule
\end{tabularx}
\par\smallskip
{\small\bfseries B. Familiar-creator adjustment and comparison with the strongest reproduced baseline\par}\vspace{1pt}
\begin{tabularx}{\linewidth}{@{}>{\raggedright\arraybackslash}X >{\raggedright\arraybackslash}X r r@{}}
\toprule
\textbf{Our configuration} & \textbf{Reference} & \textbf{Difference} & \textbf{Relative gain} \\
\midrule
GRU with familiar-creator adjustment & Unadjusted GRU & +0.00167 & +5.5\% \\
TA-Rec with familiar-creator adjustment & Same TA-Rec, unadjusted selection & +0.00277 & +8.5\% \\
TA-Rec with familiar-creator adjustment & Mamba4Rec & +0.00015 & +0.4\% \\
\bottomrule
\end{tabularx}
\end{minipage}\par

\section{Conclusion}

Across five ID-based tasks, a validation-selected adjustment of familiar and new scores improves overall NDCG for every seed we tested. This makes the adjusted single model a useful first baseline. The next decision is specific to the scorer and task. Shared Softmax-CPR nearly matches separate encoders on KuaiLive with roughly one quarter of their parameters. On Twitch, changing the new-streamer scorer helps, while splitting LiveRec by group lowers overall NDCG. The KuaiRec comparison of training inputs and validation noise also shows why the two target groups should accompany the overall score. The configuration with higher overall NDCG achieves higher NDCG@20 for videos by new-to-user creators and lower NDCG@20 for videos by familiar creators.

\medskip
\appendix
\section{Tasks, eligibility and model selection}
\label{protocols}

Table~\ref{tasks} lists the prediction targets and test sizes. Familiarity is determined strictly from the request's available history.

\begin{table}[htbp]
\centering\small
\caption{Five evaluation tasks. Test sizes count requests or users as indicated.}\label{tasks}
\begin{tabularx}{\linewidth}{@{}l >{\raggedright\arraybackslash}X l@{}}
\toprule
\textbf{Task} & \textbf{Prediction and eligible candidates} & \textbf{Test size} \\
\midrule
KuaiLive & Next clicked streamer, all live streamers & 23,598 requests \\
Twitch & Next streamer, all eligible live streamers & 44,221 requests \\
Yambda & Tracks meeting the listening threshold, official 50M subset & 4,599 users \\
VTuber & Next chat channel, active channels & 23,759 requests \\
KuaiRec & Full watch of a first-exposure video, eligible unseen videos & 89,616 requests \\
\bottomrule
\end{tabularx}
\end{table}

KuaiLive uses the original live-click dataset \cite{qu2025kuailive}. A streamer's room must be live at the request time. Its second, sampled protocol ranks the target against up to 10,000 fixed active alternatives. Twitch uses the released 100K split and 16-event prefixes \cite{rappaz2021live}. VTuber predicts chat participation from the June 2022 logs \cite{sigvt2022vtuber}. These live tasks average single-target NDCG@20 over requests: a target at rank $r\le20$ contributes $1/\log_2(1+r)$, and a lower-ranked target contributes zero.

Yambda uses the official 50-million-interaction subset. Its Listen+ task counts tracks that meet the evaluation code's threshold of 50\% of the track duration. At rank ten the evaluator divides aggregate discounted gain by aggregate ideal gain \cite{ploshkin2025yambda}. KuaiRec uses the 2.0 large interaction matrix \cite{gao2022kuairec}. Each eligible video has a known creator and at least five full watches during training, was observed globally before the request, and has never appeared for the current viewer. The target must be watched for its full duration. A creator becomes familiar after a prior watch lasting at least the smaller of seven seconds and the video's duration. We first average target gain within each viewer, then average over viewers. Cohort means use viewers with an eligible target in that cohort.

\subsection{Training and validation settings}

The constant weights used for group probability mixing are selected on validation data. In the KuaiRec shared-encoder control, a projection transforms the same history representation for each group while both groups share the candidate embeddings. We compare a constant group weight with a learned request-specific weight in Appendix~\ref{controlsKR}.

\textbf{Live streaming.} KuaiLive uses the penultimate and last interactions of each user for validation and test (4,836,470 training points and 23,398 validation requests). Its encoder takes the last 50 clicks strictly before the request. Membership uses all strictly earlier clicks. The 64-dimensional SASRec has one layer, four heads and zero dropout. Twitch supplies 1,148,841 training points and 46,878 validation events. Both encoder and membership use the 16-event prefix. Each expert selects its checkpoint on its own cohort's validation NDCG@20. VTuber has 449,198 training points, 23,766 validation events and 865 channels. Its encoder takes the latest 50 events. These models use batch size 1,024, learning rate $10^{-3}$ and at most 100 epochs. Constant group weights use a 49-point validation grid from 0.02 to 0.98.

\textbf{Yambda.} SASRec uses a 200-event history, two layers, two attention heads, batch size 256, learning rate $10^{-3}$ and one uniform negative per positive. We fit for 100 epochs, choose the familiar-song offset by native validation NDCG@100, then refit for 100 epochs on the full training split and report native test NDCG@10 with the offset fixed. Averaging uses two 64-dimensional prediction distributions before group adjustment.

\textbf{KuaiRec.} In local time (Asia/Shanghai), train on July 5--August 23, validate on August 24--29, and test on August 30--September 5, 2020. The catalogue contains 6,640 videos that meet the training full-watch and creator requirements. Users need five effective training watches. Events sharing a timestamp use only earlier history, with at most one target per user at that timestamp. The encoder sees the most recent 50 effective watches. Creator membership uses the full effective-watch history and the exposure filter uses all prior impressions. The GRU has two layers, width 64 and dropout 0.2. Its gate is a $6\to16\to1$ network. TA-Rec uses effective batch size 256 and up to 50 epochs per stage. Direct ranking retains its stage boundary, optimizer reset, order of training examples and early-stop rule.

\section{Paired results by random seed}
\label{seeds}

Table~\ref{seedtable} reports adjusted minus original test NDCG for the shared models in Table~\ref{five}. Each entry compares the same seed, task and candidate rule. The seeds repeat training on the same split. For KuaiRec, each scoring procedure follows its validation checkpoint-selection rule. For Yambda, the validation-selected offset is carried into the official refit. The numerical supplement includes both test scores for every pair.

\begin{table}[htbp]
\centering\small
\caption{Our single-model grouping adjustment minus the unadjusted version we trained, by seed. The reference is SASRec for KuaiLive, Yambda and VTuber, LiveRec for Twitch, and GRU for KuaiRec. Cells are absolute NDCG differences.}\label{seedtable}
\begin{tabularx}{\linewidth}{@{}X r r r@{}}
\toprule
\textbf{Dataset} & \textbf{Seed 42} & \textbf{Seed 43} & \textbf{Seed 44} \\
\midrule
KuaiLive & +0.01789 & +0.01855 & +0.01864 \\
Twitch & +0.00585 & +0.00512 & +0.00402 \\
Yambda & +0.02212 & +0.02164 & +0.02339 \\
VTuber & +0.01163 & +0.01209 & +0.01158 \\
KuaiRec & +0.00155 & +0.00178 & +0.00168 \\
\bottomrule
\end{tabularx}
\end{table}

\section{Additional comparisons for live streaming and music}
\label{controls}

\subsection{All live streamers, sampled streamers and title features}
Table~\ref{kuailive} reports all model replacements in the KuaiLive experiment, including an average of two separately trained unified models. The single-model reference uses an additive offset, whereas replacements use within-group normalization and a constant group weight.

\begin{table}[htbp]
\centering\small
\caption{KuaiLive on all live streamers, three-seed mean NDCG@20 and sample standard deviation. Differences in the upper block use the adjusted shared SASRec (0.34802). In the lower block, group probabilities are held at the original SASRec values and differences use its original ranking (0.32966).}\label{kuailive}
\begin{tabularx}{\linewidth}{@{}>{\raggedright\arraybackslash}X r r r r@{}}
\toprule
\textbf{Scorers used to rank the two groups} & \textbf{NDCG@20} & \textbf{Std. dev.} & \textbf{Difference} & \textbf{Relative} \\
\midrule
Unified SASRec & 0.32966 & 0.00114 & −0.01836 & −5.3\% \\
Unified SASRec with familiar-streamer offset & 0.34802 & 0.00075 & --- & --- \\
Two unified models averaged, then adjusted & 0.35344 & 0.00033 & +0.00542 & +1.6\% \\
Familiar-streamer expert, unified on new streamers & 0.36754 & 0.00034 & +0.01952 & +5.6\% \\
Unified on familiar streamers, new-streamer expert & 0.35079 & 0.00156 & +0.00277 & +0.8\% \\
Two independently trained experts & 0.36901 & 0.00070 & +0.02099 & +6.0\% \\
\midrule
Original group probabilities, expert for familiar streamers & 0.35424 & 0.00083 & +0.02458 & +7.5\% \\
Original group probabilities, expert for new streamers & 0.32821 & 0.00201 & −0.00145 & −0.4\% \\
\bottomrule
\end{tabularx}
\end{table}

The original KuaiLive paper reports 0.3442 for SASRec against 10,000 sampled live negatives \cite{qu2025kuailive}. Our sampled comparison uses 23,598 of the original 23,772 test rows with available history. With our sampled live candidates, the adjusted single model, adjusted model average and two independently trained models score 0.49394, 0.49890 and 0.51049 respectively.

Adding the same title features to Softmax-CPR and the independent models gives 0.36854 and 0.37111 on all live candidates (unrounded difference 0.00257). Title embeddings use only training streams. A 128-to-64 projection adds 8,192 parameters to each system. The resulting implementations have 29.05 and 115.99 million parameters, respectively.

\subsection{Twitch encoder comparisons}\label{twitchEnc}
Table~\ref{twitch} reports the full NARM/HGN comparison. NARM weights recurrent states, while HGN gates past interactions and uses a learned user embedding. A second comparison uses 64-dimensional LiveRec \cite{rappaz2021live}. A single adjusted LiveRec scores 0.58204, and training two LiveRec models for the separate groups gives 0.54457.

\begin{table}[htbp]
\centering\small
\caption{Twitch on the same 44,221 requests. Softmax-CP is an existing method we ran. The NARM pairs are our combinations and share familiar-streamer weights within a seed. Both gain columns compare overall three-seed NDCG@20 to Softmax-CP. Group scores use final ranks in the combined list.}\label{twitch}
\begin{tabularx}{\linewidth}{@{}>{\raggedright\arraybackslash}X r r r r r@{}}
\toprule
\textbf{Familiar / new scorer} & \textbf{Overall} & \textbf{Familiar} & \textbf{New} & \textbf{Difference} & \textbf{Relative} \\
\midrule
Softmax-CP (shared SASRec) & 0.59310 & 0.87204 & 0.25331 & --- & --- \\
NARM / NARM & 0.60249 & 0.86920 & 0.27760 & +0.00939 & +1.6\% \\
NARM / HGN & 0.61202 & 0.86909 & 0.29886 & +0.01891 & +3.2\% \\
\bottomrule
\end{tabularx}
\end{table}

\subsection{Model width and prediction averaging}
Table~\ref{shared} crosses width or averaging with the score adjustment. The Yambda catalogue contains 631,003 songs. On VTuber, 18,271 of 23,759 targets revisit a previously used chat channel. Its separately trained models for familiar and new channels score 0.84518.

\begin{table}[htbp]
\centering\small
\caption{Our Yambda and VTuber controls. The difference and relative gain compare our group adjustment to the unadjusted scores of the same model in that row. Yambda uses a song offset and NDCG@10, VTuber a fixed group probability and NDCG@20.}\label{shared}
\begin{tabularx}{\linewidth}{@{}l >{\raggedright\arraybackslash}X r r r r@{}}
\toprule
\textbf{Task} & \textbf{Predictor} & \textbf{Original} & \textbf{Adjusted} & \textbf{Difference} & \textbf{Relative} \\
\midrule
Yambda & 64-dimensional SASRec & 0.07291 & 0.09530 & +0.02238 & +30.7\% \\
Yambda & Average of two 64-dimensional SASRec models & 0.08035 & 0.10001 & +0.01966 & +24.5\% \\
Yambda & 128-dimensional SASRec & 0.08598 & 0.10579 & +0.01981 & +23.0\% \\
VTuber & 64-dimensional SASRec & 0.83500 & 0.84676 & +0.01176 & +1.4\% \\
VTuber & Average of two 64-dimensional SASRec models & 0.84033 & 0.84926 & +0.00893 & +1.1\% \\
VTuber & 108-dimensional SASRec & 0.83692 & 0.84708 & +0.01016 & +1.2\% \\
\bottomrule
\end{tabularx}
\end{table}

\section{KuaiRec model and training ablations}
\subsection{Sharing the encoder and learning the group weight}\label{controlsKR}
A 64-dimensional gated recurrent unit (GRU) scores 0.03020, or 0.03187 with a familiar-creator offset and checkpoint selection by adjusted validation ranking. Independent GRUs score 0.02630. A shared GRU with separate output tables scores 0.03048. Sharing the encoder and candidate table, then learning two $64\times64$ projections and a request-dependent group weight, gives 0.03264. The projections add 8,192 coefficients. At fixed model weights the request-dependent group weight gains 0.00133 over a validation-selected constant, with gains at every seed and a paired 95\% user-bootstrap interval of $[0.00097,0.00168]$.

\subsection{Training with corrupted targets and direct ranking}\label{krTraining}
TA-Rec \cite{mao2025ta} pretrains for consistency across diffusion steps and fine-tunes for preference alignment. Adding full-candidate cross-entropy (CE) in both stages gives user-averaged NDCG@20 of 0.03548 (seed standard deviation 0.00314) at the validation-selected learning rates $(10^{-3},10^{-4})$.

The per-seed comparison uses CE alone at fixed learning rates $(2.5\times10^{-5},10^{-7})$. Both models use the same 64-dimensional SASRec architecture, initial parameters, training order and prediction head, with separately trained weights. The corrupted-target model samples a diffusion time during training. Direct ranking uses the true video only as the CE label.

\begin{table}[htbp]
\centering\small
\caption{Our KuaiRec training ablation. The reference is our history-only direct-ranking control. Both use the same head architecture and deterministic test procedure. The gain includes the change in training input and validation noise. Values are user-macro NDCG@20.}\label{direct}
\begin{tabularx}{\linewidth}{@{}>{\raggedright\arraybackslash}X r r r r r r@{}}
\toprule
\textbf{Training input} & \textbf{Seed 42} & \textbf{Seed 43} & \textbf{Seed 44} & \textbf{Mean} & \textbf{Difference} & \textbf{Relative} \\
\midrule
History, direct ranking & 0.02304 & 0.02078 & 0.02386 & 0.02256 & --- & --- \\
History and corrupted target embedding & 0.03512 & 0.03148 & 0.03332 & 0.03330 & +0.01074 & +47.6\% \\
\bottomrule
\end{tabularx}
\end{table}

Table~\ref{direct} gives the overall results at each seed. The paired intervals in Figure~\ref{effects} resample users after averaging differences over matched seeds. The familiar-creator and new-creator means have different user denominators.

\subsection{Inference noise and loss components}
With the corrupted-target checkpoints fixed, switching test-time noise on versus off changes overall mean NDCG by $1.55\times10^{-7}$ (95\% interval $[-0.000035,0.000034]$).

A loss ablation separates the contribution of ranking supervision from that of reconstruction. At the same low learning rates, a dot-product scorer reaches 0.03290 using reconstruction error and temporal consistency in pretraining, preference alignment in fine-tuning, and candidate-ranking cross-entropy in both stages. Removing the mean squared error for reconstructing the target embedding raises the score to 0.03522. Removing CE lowers it to 0.00540. With the scorer that also uses candidate features and the higher learning-rate pair, the complete objectives attain 0.03548 versus 0.02528 for CE alone. The value of the auxiliary objectives depends on the scoring and optimization settings.

The new-creator advantage may reflect how target conditioning affects generalization. Distinguishing that explanation from the effect of validation noise requires varying the two factors independently.

\section{KuaiRec session reconstruction and first-exposure evaluation}\label{reconstruction}

\textbf{Reproducing the released sessions.} A duplicate log entry can make a single view appear to be two consecutive views. Earlier work measured how redundant Amazon review records affected recommendation benchmarks \cite{basaran2017redundancies}. A KuaiRec repository user reported duplicate user--video--timestamp keys \cite{kuairecduplicates}. Of the 12,530,806 rows in the KuaiRec 2.0 large interaction matrix \cite{gao2022kuairec}, 965,819 were additional copies identical across all original fields. To reconstruct the DreamRec release \cite{yang2023dream,dreamrecdata}, we retained events with a watch ratio of at least 2 and videos with at least five such events. We ordered each user's events by timestamp and original row number, and started a new session after a gap of more than three hours. Sessions with at least three events entered the chronological 80/10/10 split by session start time. We recovered all 92,090 sessions in the released request order. The target video, the history of up to ten videos and its encoded length matched for all 737,163 predictions.

\textbf{Effect of duplicate records.} For each set of byte-identical rows, we kept the earliest. Views of the same video with a different timestamp or payload remained eligible. We removed 61,097 later copies from the released sample and rebuilt the histories, preserving the original session assignments, the 7,261-video vocabulary and all remaining targets, including those in sessions shortened to fewer than three events. The training, validation and test sets retained 565,045, 57,667 and 53,354 requests after removing 39,777, 19,328 and 1,992 copies, respectively. Each original target maps to a source row and either a cleaned request index or a deletion flag. The share of targets identical to the preceding video fell from 27.11\% to 2.68\% on validation and from 5.42\% to 1.88\% on test.

On the original split, a fixed CARD checkpoint \cite{yan2026card} scored 0.26565 validation NDCG@20 and 0.05351 test NDCG@20. We kept the mean validation scores for immediate repeats and other targets fixed, then weighted the two groups by their test proportions. This gave a validation score of 0.05365, showing how strongly target composition affected the score of this checkpoint.

\textbf{First-exposure task in the main tables.} We built a separate evaluation from the deduplicated viewing log. At each request, we exclude every video already shown to the viewer. A full watch on first exposure is a positive target. We label each candidate by whether the viewer has previously watched another video by the same creator, using the effective-watch threshold in Appendix~\ref{protocols}. Tables~\ref{five} and~\ref{kuaibaselines} use the resulting 89,616 test requests from 6,429 viewers. Of the targets, 23,286 are new videos by familiar creators and 66,330 are videos by new creators.

\textbf{Numerical supplement.} The accompanying JSON file contains per-seed results, the matched KuaiLive controls, and KuaiRec paired effects with intervals.

\begingroup
\small
\setlength{\parskip}{0pt}
\makeatletter
\def\@listi{\leftmargin\leftmargini\topsep 3pt\parsep 0pt\itemsep 2pt}
\makeatother
\bibliographystyle{plain}
\bibliography{references}

\begin{thebibliography}{10}

\bibitem{kuairecduplicates}
{Alice1998}.
\newblock Duplicate records in the big matrix.
\newblock KuaiRec repository, issue 2, 2022.
\newblock \url{https://github.com/chongminggao/KuaiRec/issues/2}.

\bibitem{basaran2017redundancies}
Daniel Basaran, Eirini Ntoutsi, and Arthur Zimek.
\newblock Redundancies in data and their effect on the evaluation of
  recommendation systems: A case study on the {Amazon Reviews} datasets.
\newblock In {\em Proceedings of the 2017 SIAM International Conference on Data
  Mining}, pages 390--398, 2017.

\bibitem{cprcode}
Haw-Shiuan Chang, Nikhil Agarwal, and Andrew McCallum.
\newblock Softmax-cpr recommendation: Author implementation.
\newblock Source repository, 2024.
\newblock Pinned commit bd16e8087dc1c3e1cd39980f2d4bb9868702f6ef.

\bibitem{chang2024copy}
Haw-Shiuan Chang, Nikhil Agarwal, and Andrew McCallum.
\newblock To copy, or not to copy; that is a critical issue of the output
  softmax layer in neural sequential recommenders.
\newblock In {\em Proceedings of the 17th ACM International Conference on Web
  Search and Data Mining}, 2024.

\bibitem{gao2022kuairec}
Chongming Gao, Shijun Li, Wenqiang Lei, Jiawei Chen, Biao Li, Peng Jiang,
  Xiangnan He, Jiaxin Mao, and Tat-Seng Chua.
\newblock {KuaiRec}: A fully-observed dataset and insights for evaluating
  recommender systems.
\newblock In {\em Proceedings of the 31st ACM International Conference on
  Information and Knowledge Management}, pages 540--550, 2022.

\bibitem{kang2018sasrec}
Wang-Cheng Kang and Julian McAuley.
\newblock Self-attentive sequential recommendation.
\newblock In {\em IEEE International Conference on Data Mining}, 2018.

\bibitem{latifi2021session}
Sara Latifi, Noemi Mauro, and Dietmar Jannach.
\newblock Session-aware recommendation: A surprising quest for the
  state-of-the-art.
\newblock {\em Information Sciences}, 573:291--315, 2021.

\bibitem{li2024right}
Jiayu Li, Aixin Sun, Weizhi Ma, Peijie Sun, and Min Zhang.
\newblock Right tool, right job: Recommendation for repeat and exploration
  consumption in food delivery.
\newblock In {\em Proceedings of the 18th ACM Conference on Recommender
  Systems}, pages 643--653, 2024.

\bibitem{li2017narm}
Jing Li, Pengjie Ren, Zhumin Chen, Zhaochun Ren, Tao Lian, and Jun Ma.
\newblock Neural attentive session-based recommendation.
\newblock In {\em Proceedings of the 26th ACM International Conference on
  Information and Knowledge Management}, 2017.

\bibitem{li2023basket}
Ming Li, Sami Jullien, Mozhdeh Ariannezhad, and Maarten de~Rijke.
\newblock A next basket recommendation reality check.
\newblock {\em ACM Transactions on Information Systems}, 41(4):116:1--116:29,
  2023.

\bibitem{li2023repetition}
Ming Li, Ali Vardasbi, Andrew Yates, and Maarten de~Rijke.
\newblock Repetition and exploration in sequential recommendation.
\newblock In {\em Proceedings of the 46th International ACM SIGIR Conference on
  Research and Development in Information Retrieval}, pages 2532--2541, 2023.

\bibitem{liu2024mamba}
Chengkai Liu, Jianghao Lin, Jianling Wang, Hanzhou Liu, and James Caverlee.
\newblock {Mamba4Rec}: Towards efficient sequential recommendation with
  selective state space models.
\newblock {\em arXiv:2403.03900}, 2024.

\bibitem{ma2019hgn}
Chen Ma, Peng Kang, and Xue Liu.
\newblock Hierarchical gating networks for sequential recommendation.
\newblock In {\em Proceedings of the 25th ACM SIGKDD International Conference
  on Knowledge Discovery and Data Mining}, pages 825--833, 2019.

\bibitem{mao2025ta}
Wenyu Mao, Jiancan Wu, Guoqing Hu, Zhengyi Yang, Wei Ji, and Xiang Wang.
\newblock On efficiency-effectiveness trade-off of diffusion-based
  recommenders.
\newblock In {\em Advances in Neural Information Processing Systems},
  volume~38, 2025.

\bibitem{ploshkin2025yambda}
A.~Ploshkin, V.~Tytskiy, A.~Pismenny, V.~Baikalov, E.~Taychinov, A.~Permiakov,
  D.~Burlakov, E.~Krofto, and N.~Savushkin.
\newblock {Yambda-5B}: A large-scale multi-modal dataset for ranking and
  retrieval.
\newblock arXiv:2505.22238, 2025.

\bibitem{qu2025kuailive}
Changle Qu, Sunhao Dai, Ke~Guo, Xiao Zhang, Liqin Zhao, Shijun Wang, Yanan Niu,
  Lantao Hu, Han Li, and Jun Xu.
\newblock {KuaiLive}: A real-time interactive dataset for live streaming
  recommendation.
\newblock In {\em Proceedings of the 49th International ACM SIGIR Conference on
  Research and Development in Information Retrieval}, 2026.

\bibitem{rappaz2021live}
J{\'e}r{\'e}mie Rappaz, Julian McAuley, and Karl Aberer.
\newblock Recommendation on live-streaming platforms: Dynamic availability and
  repeat consumption.
\newblock In {\em Proceedings of the 15th ACM Conference on Recommender
  Systems}, 2021.

\bibitem{ren2019repeatnet}
Pengjie Ren, Zhumin Chen, Jing Li, Zhaochun Ren, Jun Ma, and Maarten de~Rijke.
\newblock {RepeatNet}: A repeat aware neural recommendation machine for
  session-based recommendation.
\newblock In {\em Proceedings of the AAAI Conference on Artificial
  Intelligence}, 2019.

\bibitem{su2026gda}
Jinzhao Su, Shiyu Liu, Shunzhi Yang, Chang-Dong Wang, Shengli Sun, and Zhenhua
  Huang.
\newblock A unified framework for sequential recommendation with gated
  differential amplified attention and repetition--exploration intent modeling.
\newblock {\em Neural Networks}, 2026.

\bibitem{sigvt2022vtuber}
Yasuaki Uechi.
\newblock {VTuber 1B}: Large-scale live chat and moderation events dataset.
\newblock Dataset and source repository, 2022.
\newblock June 2022 chat partition used in this study. Accessed November 11,
  2026.

\bibitem{yan2026card}
Qilong Yan, Yifei Xing, Dugang Liu, Jingpu Duan, and Jian Yin.
\newblock Enhancing guidance for missing data in diffusion-based sequential
  recommendation.
\newblock {\em arXiv:2601.15673}, 2026.

\bibitem{dreamrecdata}
Zhengyi Yang.
\newblock Provenance of the {KuaiRec} session data distributed with {DreamRec}.
\newblock DreamRec repository, issue 3, 2023.
\newblock \url{https://github.com/YangZhengyi98/DreamRec/issues/3}.

\bibitem{yang2023dream}
Zhengyi Yang, Jiancan Wu, Zhicai Wang, Xiang Wang, Yancheng Yuan, and Xiangnan
  He.
\newblock Generate what you prefer: Reshaping sequential recommendation via
  guided diffusion.
\newblock In {\em Advances in Neural Information Processing Systems}, 2023.

\end{thebibliography}
\endgroup
\end{document}